\documentclass[
 reprint,
 amsmath,amssymb,
 aps,
]{revtex4-2}

\usepackage{graphicx}
\usepackage{dcolumn}
\usepackage{bm}
\usepackage{braket}
\usepackage{dsfont}
\usepackage{url}
\usepackage{xcolor}

\begin{document}

\title{Field-controlled localization in $^{13}$C nuclear spin networks in diamond}

\author{I. Peshko}
\affiliation{B.I.Stepanov Institute of Physics, NAS of Belarus, Nezavisimosti ave. 68, 220072 Minsk, Belarus}
\email{i.peshko@ifanbel.bas-net.by}

\author{Y. Talochka}
\affiliation{Meshcheryakov Laboratory of Information Technologies, Joint Institute for Nuclear Research, Joliot‑Curie Str. 6, 141980 Dubna, Moscow Reg., Russia}

\author{A. B. Mikhalychev}
\affiliation{B.I.Stepanov Institute of Physics, NAS of Belarus, Nezavisimosti ave. 68, 220072 Minsk, Belarus}

\author{A. P. Nizovtsev}
\affiliation{B.I.Stepanov Institute of Physics, NAS of Belarus, Nezavisimosti ave. 68, 220072 Minsk, Belarus}

\author{A. Khvedelidze}
\affiliation{Meshcheryakov Laboratory of Information Technologies, Joint Institute for Nuclear Research, Joliot‑Curie Str. 6, 141980 Dubna, Moscow Reg., Russia}

\date{\today}

\begin{abstract}
$^{13}$C nuclear-spin networks in diamond are promising platforms for quantum information processing owing to their long coherence times and the possibility of initialization and readout via nitrogen-vacancy (NV) centers. We investigate how the orientation of an external magnetic field controls excitation and polarization dynamics in three-dimensional $^{13}$C networks governed by dipolar interactions. Numerical simulations show that suitable field orientations strongly suppress the spreading of a single excitation in a fully polarized spin bath and of a local polarization perturbation in an initially unpolarized bath. A group-theoretical analysis identifies symmetry-forbidden excitation-transfer channels in symmetric clusters and establishes the corresponding restrictions on the accessible dynamical subspace. At atomically rough $^{12}$C–$^{13}$C interfaces, we find localized single-excitation states and suppressed polarization leakage into the bulk over the simulated time interval. These results demonstrate that magnetic-field orientation and network geometry provide control over excitation and polarization dynamics in diamond-based spin networks.
\end{abstract}

\maketitle

\section{INTRODUCTION}

Diamond containing nitrogen-vacancy (NV) centers and spin-$1/2$ $^{13}$C nuclei provides a promising platform for solid-state quantum registers and memories. Long nuclear-spin coherence times, together with the possibility of initialization, control, and readout through hyperfine coupling to optically addressable NV electron spins, have motivated extensive research on these systems \cite{Wrachtrup2001,Jelezko2004,Maurer2012,Taminiau2014,Marcks2025}. Beyond their coupling to the NV, the nuclei interact with one another through magnetic dipole-dipole interactions, forming spin networks whose intrinsic dynamics can redistribute initially localized excitation and polarization through energy-conserving flip-flop processes.

On longer length and time scales, this redistribution is commonly described as nuclear spin diffusion \cite{Bloembergen1949}. Spin diffusion can carry polarization away from an initialized region. Controlling this transport is therefore important for both polarization transfer and local information retention. The strengths of the dipolar couplings depend on the orientation of the external magnetic field relative to the interspin vectors \cite{Slichter1990}. The field direction therefore provides a means of modifying spin transport without changing the positions of the nuclei. Understanding how this angular dependence combines with network geometry to suppress the spreading of excitations and polarization is the central question of this work.

Advances in isotope-controlled diamond growth offer opportunities to investigate these questions experimentally. Chemical vapor deposition (CVD) growth using isotopically modified methane ($^{13}$CH$_4$) enables the production of diamond samples with $^{13}$C fractions ranging from almost 0\% to nearly 100\% \cite{Balasubramanian2009,BarGill2013}. Recent advances have demonstrated the growth of ultrathin $^{13}$C-enriched layers with thicknesses of $1$ nm or less embedded within isotopically pure $^{12}$C diamond matrices \cite{Unden2018,vetter2026}. In parallel, bottom-up approaches utilizing diamondoid molecular seeds have been demonstrated for the low-temperature synthesis of diamond nanocrystals \cite{Zapata2017,Alkahtani2019}. Extending this strategy to selectively $^{13}$C-substituted molecular precursors offers a promising route toward engineering compact nuclear-spin clusters with deterministically prescribed dipolar coupling networks \cite{Zapata2017,Nizovtsev2021}.

Complementary advances in quantum sensing enable reconstruction of the three-dimensional spatial distribution of $^{13}$C nuclei in diamond using individual NV centers as quantum sensors. Atomic-scale imaging has been demonstrated for a cluster of $27$ nuclear spins \cite{Abobeih2019} and subsequently extended to a network of $50$ spins \cite{vanDeStolpe2024}. These capabilities provide tools for experimentally characterizing the spatial arrangement of nuclear spins.

In this work, we combine numerical simulations with symmetry analysis to investigate how the orientation of an external magnetic field controls excitation and polarization dynamics in $^{13}$C nuclear-spin networks. We consider both compact clusters and atomically rough $^{12}$C-$^{13}$C interfaces. In compact clusters, we identify field orientations that strongly suppress the spreading of a single excitation and retain a substantial fraction of an initially localized polarization in an unpolarized spin environment. Symmetry analysis identifies forbidden transfer channels and constrains the accessible dynamical subspace, while numerical simulations determine the degree of localization. At isotopic interfaces, we find localized single-excitation states and suppressed polarization leakage into the bulk over the simulated time intervals. These results demonstrate field-controlled suppression of excitation and polarization transport in diamond nuclear-spin networks.

The remainder of this paper is organized as follows. In Sec.~II, we introduce the secular dipolar Hamiltonian for interacting $^{13}$C spins and formulate symmetry-based selection rules for excitation transfer. In Sec.~III, we examine single-excitation localization and the evolution of initially localized polarization in finite spin networks, with an unpolarized environment considered in the latter case. We then extend the analysis to $^{12}$C-$^{13}$C interfaces, using single-excitation calculations and tree tensor-network (TTN) simulations of polarization dynamics. Section~IV summarizes our findings.

\section{Model}

\subsection{Hamiltonian and Secular Approximation}

We consider compact $^{13}$C nuclear-spin clusters and atomically rough $^{12}$C--$^{13}$C interfaces. The networks are formed by $^{13}$C nuclei occupying selected sites of the diamond lattice. Our model focuses on their intrinsic evolution following state preparation. 

We assume that the NV center is sufficiently separated from the nuclear-spin network that it only weakly perturbs the intrinsic nuclear dynamics, while retaining hyperfine couplings suitable for initialization and readout. NV-induced interactions can be reduced by preparing the electron spin in a state with a small effective hyperfine field; an example is the $m_S=0$ state when the magnetic field is aligned with the NV axis. In this configuration, the projected hyperfine interaction vanishes at first order, although residual second-order interactions remain. The small magnitude of these corrections in an experimentally relevant regime is supported by a full-Hamiltonian calculation for nearest-neighbor $^{13}$C spin pairs, which found relative electron-mediated changes in the effective pair coupling below $2.5\times10^{-4}$ for the parameters considered \cite{Bartling2022} (Supplemental Material, Sec.~VII.D). Furthermore, taking a cryogenic electron-spin relaxation time of $T_1=3600$ s \cite{Abobeih2018}, the probability of a relaxation-induced change in the electron state during the approximately $0.5$ s evolution times considered here is of order $10^{-4}$. We therefore neglect electron-spin relaxation and residual NV-mediated interactions as a leading-order approximation. Testing the robustness of the predicted localization against residual NV-induced perturbations, particularly for off-axis magnetic fields, remains a direction for future work.

Although the preparation and readout protocols are not explicitly modeled here, NV-based sensing remains possible in principle for off-axis magnetic fields~\cite{Alvarez2015}. Field-induced mixing of the electronic spin states can be accounted for by selecting a suitable pair of field-dependent electronic eigenstates and adjusting the control and readout protocols according to the corresponding transition frequencies and effective hyperfine couplings. Local nuclear polarization could then be probed via resonant polarization transfer to the NV electron spin~\cite{Scheuer2017}.

Within this approximation, the nuclear spins interact through magnetic dipole-dipole coupling. In an external magnetic field the Hamiltonian consists of the nuclear Zeeman term and the dipole-dipole interaction:
\begin{equation}
\hat{H} = \hat{H}_Z + \hat{H}_{dd},
\label{eqham}
\end{equation}
where Zeeman term
\begin{equation}
\hat{H}_Z = -\frac{\gamma_n}{2\pi} \sum_{i=1}^N \boldsymbol{B}  \cdot \hat{\boldsymbol{I}}_i,
\label{HZeeman}
\end{equation}
and dipole-dipole interaction term
\begin{equation}
\hat{H}_{dd} = \frac{\mu_0}{8\pi^2} \sum_{i<j} \frac{\gamma_n^2 \hbar}{r_{ij}^3} \left[ \hat{\boldsymbol{I}}_i \cdot \hat{\boldsymbol{I}}_j - 3(\hat{\boldsymbol{I}}_i \cdot \mathbf{\hat{r}}_{ij})(\hat{\boldsymbol{I}}_j \cdot \mathbf{\hat{r}}_{ij}) \right],
\label{Hddfull}
\end{equation}
$\gamma_n  \approx 2\pi \times 10.705$ MHz T$^{-1}$ – gyromagnetic ratio for the \(^{13}\text{C}\) nuclei, \(\mu_0 = 4\pi \times 10^{-7} N A^{-2} \, \) – vacuum permeability, $\boldsymbol{B}$ – magnetic field vector, $\hat{\boldsymbol{I}}_i$ – spin operator corresponding to the $i$-th nuclear spin of $^{13}$C, $\mathbf{\hat{r}}_{ij}$ – unit vector from the $i$-th spin to the $j$-th. Hamiltonians (\ref{HZeeman})-(\ref{Hddfull}) are expressed in frequency units (Hz).

Furthermore, we assume that the external magnetic field is strong enough that the nuclear Zeeman energy dominates other terms, effectively quantizing the nuclear spins along the axis of the applied field. This corresponds to the usual magnetic fields used when working with NV-centers and $^{13}$C in diamond ($\left|\boldsymbol{B}\right|$ of order $10^{-3}-10^{-1}$ T). Under this condition, we apply the \textit{secular approximation}, retaining only terms in $\hat{H}_{dd}$ that commute with the Zeeman Hamiltonian \cite{Slichter1990}.

With the quantization axis chosen along $\boldsymbol{B}$, we introduce the ladder operators $\hat{I}_i^{\pm}=\hat{I}_i^x\pm i\hat{I}_i^y$. Transforming to a \textit{frame rotating} at the nuclear Larmor frequency removes the Zeeman term. The effective Hamiltonian in this frame is therefore the secular dipole--dipole Hamiltonian:
\begin{equation}
\hat{H} \approx \hat{H}^{sec}_{dd} \approx \sum_{i<j} J_{ij}^{zz} \hat{I}_i^z \hat{I}_j^z + \sum_{i<j} J_{ij}^{\perp} (\hat{I}_i^+ \hat{I}_j^- + \hat{I}_i^- \hat{I}_j^+),
\label{HddSecular}
\end{equation}
where the coupling constants are:
\begin{equation}
J_{ij}^{zz} = \frac{\mu_0 \gamma_n^2 \hbar}{8\pi^2 r_{ij}^3} (1 - 3\cos^2\theta_{ij}), \quad J_{ij}^{\perp} = -\frac{1}{4} J_{ij}^{zz},
\label{CouplingConstants}
\end{equation}
and $\theta_{ij}$ is the angle between $\boldsymbol{B}$ and $\boldsymbol{r}_{ij}$. The first term in Eq.~(\ref{HddSecular}) represents static dipolar shifts, while the second term describes energy-conserving flip-flop processes that enable the coherent transfer of spin excitations across the network. This Hamiltonian conserves the total magnetization and therefore the excitation number under unitary evolution.

Both coupling coefficients vanish when $\cos^2\theta_{ij}=1/3$, corresponding to the magic angle $\theta_{\mathrm{m}}=\arccos(1/\sqrt{3})\approx54.7^\circ$ between the magnetic field and the interspin axis. This cancellation applies to the secular interaction retained in Eq.~(4), rather than to the full dipolar Hamiltonian.

Further, we consider two initial conditions to examine how magnetic-field orientation and network geometry affect spin transport. First, we initialize a single excitation in an otherwise fully polarized network, so that the dynamics is restricted to the single-excitation subspace. Second, we initialize a local polarization perturbation on the source spin while the remaining spins form an unpolarized bath described by a maximally mixed state. The latter initial condition involves multiple excitations and cannot be restricted to the single-excitation subspace.

\subsection{Selection Rules and Dark States}

To examine the role of symmetry in localization in the considered $^{13}$C networks, we decompose the spin network into a source spin $\mathcal{S}$ (initially excited) and bath $\mathcal{B}$ ($N-1$ spins). The total effective Hamiltonian (\ref{HddSecular}) can be partitioned as:
\begin{equation}
\hat{H} = \hat{H}_{\mathcal{B}} + \hat{V},
\label{eqHamDecomp}
\end{equation}
where $\hat{H}_{\mathcal{B}}$ includes all dipolar interactions within the bath, and the coupling term is:
\begin{equation}
\hat{V} = \sum_{j\in \mathcal{B}} J_{\mathcal{S}j}^{zz} \hat{I}_\mathcal{S}^z \hat{I}_j^z + \sum_{j\in \mathcal{B}}J^\perp_{\mathcal{S}j}(\hat{I}_\mathcal{S}^+ \hat{I}_j^-+\hat{I}_\mathcal{S}^- \hat{I}_j^+).
\label{VCoupling}
\end{equation}
We denote an orthonormal basis of the single-excitation subspace of the bath by $|\psi_\beta\rangle$.

Now, we focus on the single-excitation subspace, where the network is initialized with the excitation localized on the source spin while the bath resides in the fully polarized state, $|i\rangle = |\downarrow_\mathcal{S}, 0_\mathcal{B}\rangle$, where $|0_{\mathcal{B}}\rangle = \bigotimes_{j\in\mathcal{B}}|\uparrow_j\rangle$. The coupling between the source excitation and a bath basis state $|\psi_\beta\rangle$, with the source de-excited, $|f_\beta\rangle=|\uparrow_\mathcal{S},\psi_\beta\rangle$, is characterized by the matrix element:
\begin{equation}
M_\beta = \left<\uparrow_\mathcal{S},\psi_\beta\right|\hat{V}\left|\downarrow_\mathcal{S},0_\mathcal{B}\right> = \left<\psi_\beta\right|\hat{V}_{\text{eff}}\left|0_{\mathcal{B}}\right>,
\label{SelRuleEff}
\end{equation}
where
\begin{equation}
\hat{V}_{\text{eff}} = \sum_{j\in \mathcal{B}}J^\perp_{\mathcal{S}j} \hat{I}_j^-.
\label{VCoupEff}
\end{equation}
The action of $\hat{V}_{\text{eff}}$ on the fully polarized bath state injects the excitation into a single collective single-excitation state:
\begin{equation}
|B_{\text{c}}\rangle = \frac{1}{\mathcal{N}} \hat{V}_{\text{eff}}|0_{\mathcal{B}}\rangle = \frac{1}{\mathcal{N}} \sum_{j\in \mathcal{B}} J_{\mathcal{S}j}^\perp |j\rangle,
\label{SourceCoupledBathStateDef}
\end{equation}
termed the \textit{source-coupled bath state}, with normalization $\mathcal{N} = \sqrt{\sum_{j\in \mathcal{B}} |J_{\mathcal{S}j}^\perp|^2}$ and $|j\rangle \equiv \hat{I}_j^-|0_{\mathcal{B}}\rangle$ denoting a single excitation localized at site $j$. The coupling matrix element (\ref{SelRuleEff}) to a bath basis state $|\psi_\beta\rangle$ is therefore determined by its overlap with the source-coupled bath state:
\begin{equation}
M_\beta = \mathcal{N} \left<\psi_\beta|B_{\text{c}}\right>.
\label{MatElemOverlap}
\end{equation}

For a given magnetic-field orientation, let $G_{\mathcal{B}}$ be the spatial symmetry group of the isolated bath Hamiltonian $\hat{H}_{\mathcal{B}}$. Adding the source spin $\mathcal{S}$ retains the subgroup $G \subseteq G_{\mathcal{B}}$ whose operations leave the source fixed and preserve its couplings to the bath. The corresponding site-permutation operators $\hat{D}(g)$ satisfy $[\hat{D}(g),\hat{H}]=0$ for all $g\in G$. Since the coefficients $J^\perp_{\mathcal{S}j}$ are preserved under these permutations, the source-coupled bath state $|B_{\text{c}}\rangle$ transforms according to the totally symmetric representation $A_1$. We choose the bath basis states $|\psi_\beta\rangle$ to be adapted to the irreducible representations of $G$.

By standard group theory \cite{LandauQM}, states transforming under inequivalent irreducible representations of $G$ are orthogonal. Therefore, for a bath basis state transforming according to an irreducible representation $\Gamma_\beta$, the coupling matrix element (\ref{MatElemOverlap}) obeys the selection rule:
\begin{equation}
\Gamma_\beta \neq A_1 \implies M_\beta = 0.
\label{SelectionRuleGeneral}
\end{equation}
The states transforming according to non-trivial irreducible representations span a symmetry-protected \textit{dark subspace} with respect to excitation transfer from the source.

Since the Hamiltonian commutes with every $\hat{D}(g)$, the dynamics preserves the symmetry sectors associated with inequivalent irreducible representations of $G$. The initial source excitation transforms according to $A_1$, so the non-trivial bath sectors remain inaccessible throughout the evolution, although basis states within the same symmetry sector may mix. Assuming effective mixing within the accessible subspace, symmetry-induced restrictions on the bath degrees of freedom can favor a nonuniform time-averaged excitation distribution and enhanced retention on the source. However, rotating the magnetic field changes both the dimension of the symmetry-allowed subspace and the dipolar coupling strengths, so symmetry provides a qualitative guide rather than a standalone prediction of the degree of localization.

An analogous symmetry restriction applies to the evolution of a local polarization perturbation on the source in a maximally mixed bath. In Liouville space, where density matrices are represented as state vectors, the initial polarization perturbation transforms according to the totally symmetric representation $A_1$ of $G$. Since the Liouvillian commutes with the action of $G$ on operators, the evolving density matrix remains in the totally symmetric Liouville subspace. Its projections onto operator subspaces transforming according to non-trivial representations ($\Gamma \neq A_1$) therefore vanish at all times. This reduction of the accessible operator space can contribute to an enhanced time-averaged polarization on the source, in analogy with the restricted excitation dynamics in the single-excitation regime. The quantitative effect, however, depends on the dynamics within the allowed subspace: the many-body secular Hamiltonian can generate multi-spin correlations in an exponentially large operator space~\cite{Baum1985,Khemani2018}. While the full evolving density matrix preserves the symmetry $G$, this larger accessible space can substantially modify the dynamics compared to the single-excitation limit.

\section{Results}

\subsection{Localization of excitation in finite spin networks}

\begin{figure*}
  \centering
  \includegraphics[width=1.0\textwidth]{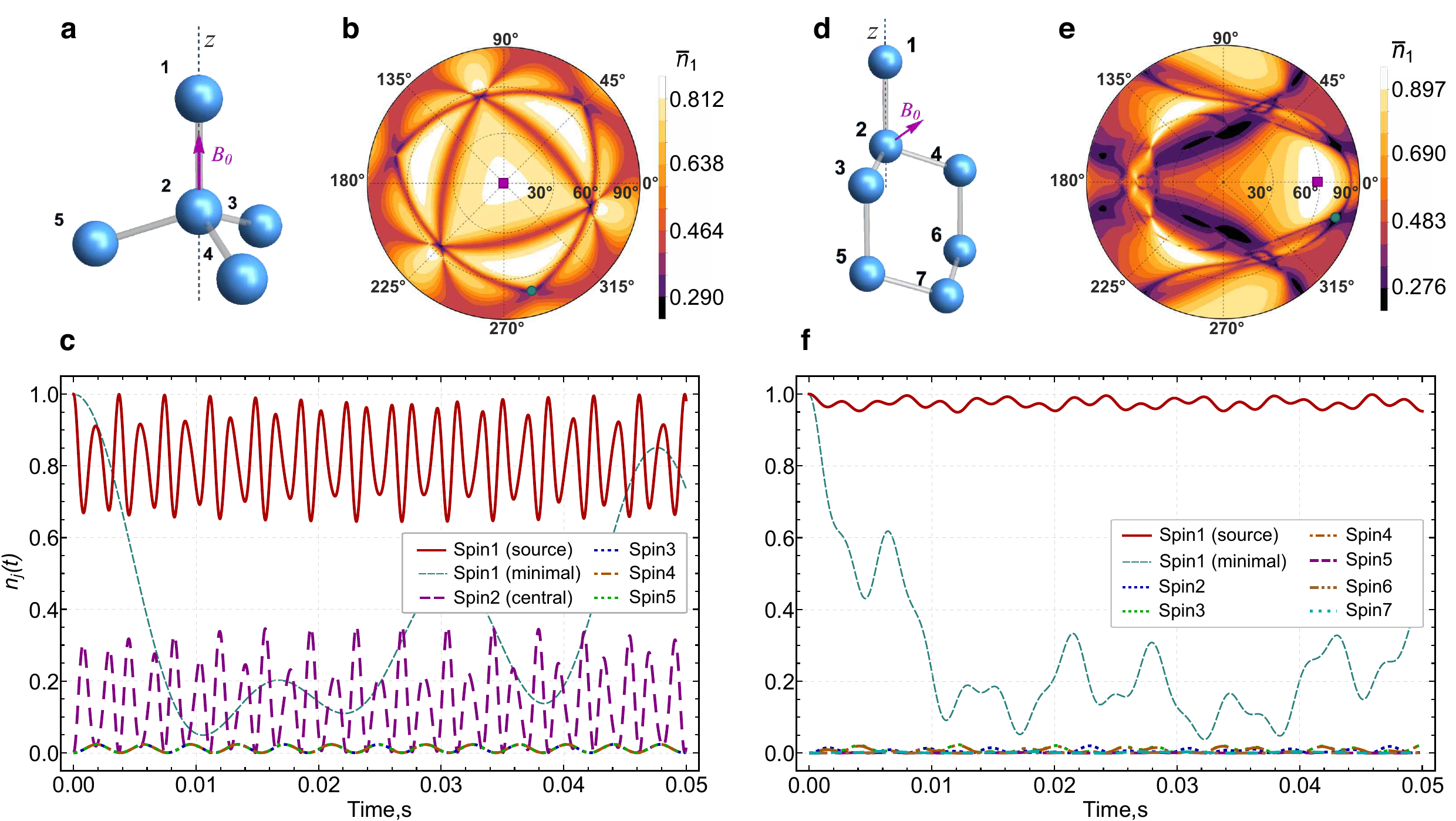}
  \caption{Localization of a single spin excitation in highly symmetric minimal $^{13}$C networks. 
\textbf{(a)} Schematic of the five-spin tetrahedral network. The source excitation is initially localized on Spin 1. The polar axis $z$ is directed along the Spin 1--Spin 2 bond, with the azimuthal angle $\varphi_B$ measured from the $x$ axis toward the $y$ axis. In this frame, Spin 3 lies in the plane $x = y$.
\textbf{(b)} Lambert azimuthal equal-area projection of the time-averaged source population $\bar{n}_1$ for the five-spin network as a function of the external magnetic field orientation. The map represents the upper hemisphere of all possible orientations, with the outer circular boundary corresponding to the equator ($\theta_B = \pi/2$). The purple square marks the field direction aligned with the
$C_3$ symmetry axis (aligned with the Spin 1--Spin 2 bond), which corresponds to the magnetic field direction yielding maximal localization. The blue circle indicates the direction associated with minimal localization. 
\textbf{(c)} Temporal evolution of the individual spin populations $n_j(t)$ in the five-spin cluster for the optimal magnetic field orientation marked by the purple square in (b). The thin dashed curve illustrates the rapid delocalization of the source spin for the minimal-localization direction marked by the blue circle. 
\textbf{(d)} Schematic of the seven-spin ``ring+tail'' structure. The excitation is initially localized on the tail spin (Spin 1). 
\textbf{(e)} Lambert azimuthal equal-area projection of the time-averaged source population $\bar{n}_1$ for the seven-spin network. The markers denote the directions of maximal (purple square) and minimal (blue circle) localization. 
\textbf{(f)} Temporal evolution of the spin populations $n_j(t)$ in the seven-spin network for the magnetic-field orientation yielding maximal localization, marked by the purple square in (e) and by the vector $\mathbf{B}_0$ in (d). The thin dashed curve corresponds to the minimal-localization direction.
In all calculations, the magnetic field strength is $|\boldsymbol{B}_0| \approx 0.04$ T. For the Lambert projections in (b) and (e), the time-averaged populations were calculated over an evolution period of $0.5$ s.}
  \label{fig:spinsExcitationDynFigure}
\end{figure*}

The simplest and most natural structure of the $^{13}$C spin network is a system of five spins, where one spin is surrounded by four nearest neighbors. In this geometry, the central spin occupies the center of a regular tetrahedron, while the four peripheral spins reside at its vertices, separated from the central spin by the nearest-neighbor distance $r_{\text{near}} = 1.544$ \AA. This highly symmetric arrangement is illustrated in Fig.~\ref{fig:spinsExcitationDynFigure}(a). All spins interact via dipole-dipole coupling, though the schematic shows only nearest-neighbor connections for visual clarity.

We assume that Spin 1 is initially excited, while the remaining four spins reside in the ground state. Accordingly, we designate Spin 1 as the source $\mathcal{S}$ and Spins 2–5 as the bath $\mathcal{B}$. When the external magnetic field $\mathbf{B}$ is oriented along the bond connecting the source Spin 1 to the central Spin 2, the isolated four-spin bath exhibits $G_{\mathcal{B}} = C_{3v}$ point-group symmetry. Because the source spin lies directly on the threefold symmetry axis, attaching it preserves all symmetry operations, yielding the $G = G_{\mathcal{B}} = C_{3v}$.

The single-excitation subspace of the four-spin bath is four-dimensional. Decomposing it into irreducible representations of the symmetry group $G$ yields:
\begin{equation}
\Gamma_{\text{bath}} = 2A_1 \oplus E.
\label{BathDecomp}
\end{equation}
The $A_1$ sector is spanned by the central-spin excitation (Spin 2) and the totally symmetric superposition of excitations on Spins 3--5. The two-dimensional $E$ sector consists of the orthogonal, non-totally symmetric combinations of these peripheral-spin excitations.

According to the selection rule (\ref{SelectionRuleGeneral}), only the $A_1$ bath sector is symmetry-allowed to couple to the source. The $E$ sector forms a two-dimensional dark subspace and remains inaccessible from the initial source excitation. Because these dark states are localized exclusively on the peripheral spins, this can enhance the time-averaged source and central spin populations, preventing complete delocalization across the cluster.

The precise dynamics, however, cannot be inferred from group-theoretical arguments alone and requires direct solution of the Schrödinger equation. To monitor the excitation transfer, we track the spin population of each site, defined as
\begin{equation}
    n_i(t) = \frac{1}{2} - \langle \hat{I}^z_{i}(t) \rangle,
    \label{eq:population}
\end{equation}
which equals unity when spin $i$ carries the full excitation and zero when it is in the ground state. 

To quantify the degree of localization across all possible magnetic field orientations, we calculate the time-averaged population of the source spin, $\bar{n}_1$, and map it using a Lambert azimuthal equal-area projection (also known as a Schmidt net), as shown in Fig.~\ref{fig:spinsExcitationDynFigure}(b). This projection rigorously preserves solid angle proportions, clearly revealing a broad parameter space where the excitation remains trapped. For a specific optimal orientation, indicated by the purple square in Fig.~\ref{fig:spinsExcitationDynFigure}(b) and corresponding to $\boldsymbol{B}$ aligned along the $C_3$ symmetry axis (the Spin 1--Spin 2 bond), the exact temporal evolution of $n_j(t)$ is presented in Fig.~\ref{fig:spinsExcitationDynFigure}(c). The observed dynamics is qualitatively consistent with the insights provided by the group-theoretical analysis. The population $n_1(t)$ remains predominantly elevated throughout the entire evolution, with a time-averaged value exceeding $0.8$, while the peripheral spins 3--5 acquire only negligible populations, in line with the isolation of the $E$-symmetry dark states. For comparison, orienting the magnetic field along a direction that minimizes this symmetry protection (blue circle in Fig.~\ref{fig:spinsExcitationDynFigure}(b)) leads to rapid delocalization of the source excitation, as illustrated by the thin dashed curve in Fig.~\ref{fig:spinsExcitationDynFigure}(c).

A more complex geometry consists of seven $^{13}$C nuclei arranged in a ``ring+tail'' configuration (Fig.~\ref{fig:spinsExcitationDynFigure}(d)), where six spins (Spins 2--7) form a closed, chair-like hexagonal ring conforming to the diamond lattice, with Spin 1 attached as a tail. When the excitation is initialized on the tail spin, the system exhibits strong localization under specific magnetic-field orientations (Fig.~\ref{fig:spinsExcitationDynFigure}(e)). Maximal localization is achieved for the orientation marked by $\mathbf{B}_0$ in Fig.~\ref{fig:spinsExcitationDynFigure}(d), for which the system possesses a mirror plane, defining the symmetry group $G = C_s$. Decomposing the single-excitation subspace of the six-spin bath into irreducible representations of $C_s$ gives:
\begin{equation}
\Gamma_{\text{bath}} = 4A_1 \oplus 2A_2,
\label{BathDecompRing}
\end{equation}
corresponding to four even ($A_1 \equiv A'$) and two odd ($A_2 \equiv A''$) bath basis states under the reflection. In accordance with the selection rule (\ref{SelectionRuleGeneral}), the two odd states decouple completely from the source ($M_\beta = 0$), forming symmetry-protected dark states that prevent the excitation from freely spreading across the ring. Although this excludes only two of the six bath modes, Fig.~\ref{fig:spinsExcitationDynFigure}(f)
shows a time-averaged source population exceeding $0.95$. The height of this plateau therefore cannot be inferred from symmetry alone; it also depends on the dynamics within the four-dimensional symmetry-allowed bath subspace. In contrast, rotating the field toward a minimal-localization direction (blue circle in Fig.~\ref{fig:spinsExcitationDynFigure}(e)) breaks mirror symmetry entirely ($G = {E}$), leading to rapid excitation delocalization (thin dashed curve in Fig.~\ref{fig:spinsExcitationDynFigure}(f)).

\subsection{Localization of polarization in finite spin networks}

We next consider polarization dynamics in an initially unpolarized bath. At realistic temperature and for the magnetic fields considered here, the nuclear Zeeman splitting is small compared with the thermal energy, resulting in a very weak thermal polarization of the $^{13}$C nuclei \cite{Slichter1990}. We therefore approximate the initial bath state by the maximally mixed state, $\hat{\rho}_{\mathcal B}(0) =\mathbb{I}_{\mathcal B}/2^{N-1}$.

Assuming a localized spin polarization is initially injected into a specific source spin $\mathcal{S}$, the total initial state of the network is given by $\rho(0) = (\mathbb{I}_{\mathcal{S}}/2 - I_z^{(\mathcal{S})}) \otimes \mathbb{I}_{\text{bath}} / 2^{N-1}$. The evolution is governed by the same secular dipole-dipole Hamiltonian as in the single-excitation case, but involves multiple excitation-number sectors and can generate multi-spin correlations. As discussed in Sec.~II.B, the initial polarization perturbation transforms according to the totally symmetric representation $A_1$ of $G$. Since the Hamiltonian preserves this symmetry, the perturbation remains in the $A_1$ operator sector, and components belonging to non-trivial representations are not generated. This restriction limits the accessible operator space and can contribute to polarization dynamics on the source. The retained fraction, however, depends on the dynamics within the allowed sector.

\begin{figure}
  \centering
  \includegraphics[width=0.48\textwidth]{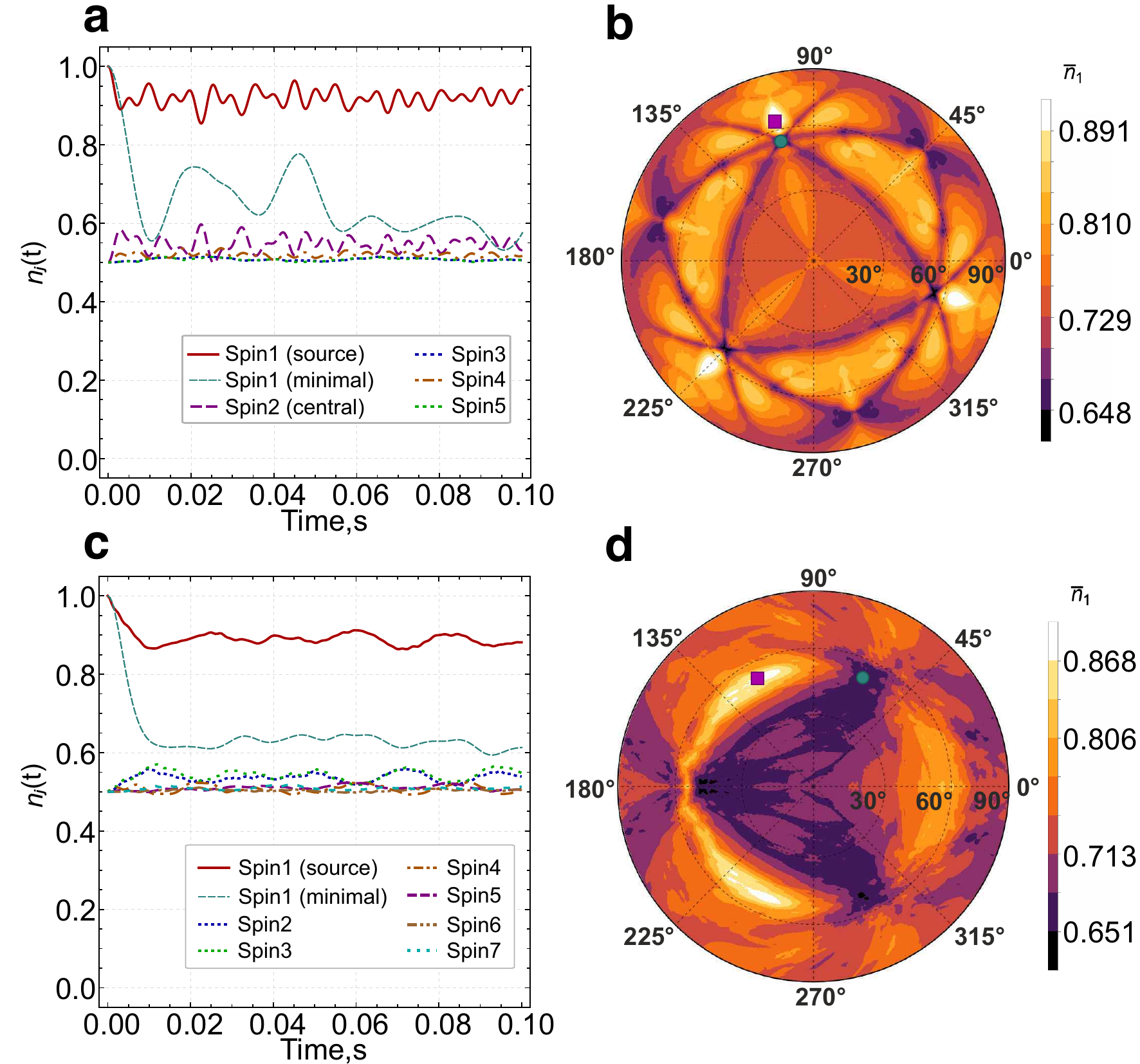}
  \caption{Localization of single-spin polarization in highly symmetric minimal $^{13}$C networks. 
\textbf{(a)} Temporal evolution of the individual spin populations $n_j(t)$ in the five-spin tetrahedral network. The source spin (Spin 1) is initially fully polarized ($n_1(0) = 1$), while the bath is completely unpolarized ($n_{j \neq 1}(0) = 0.5$). The main curves correspond to the optimal magnetic field orientation (purple square in (b)). The thin dashed curve illustrates the rapid delocalization of the source spin for the minimal-localization direction (blue circle in (b)). 
\textbf{(b)} Lambert azimuthal equal-area projection of the time-averaged source population $\bar{n}_1$ for the upper hemisphere ($\theta_B \le \pi/2$). 
\textbf{(c)} Temporal evolution of $n_j(t)$ in the seven-spin ``ring+tail'' network under identical initial conditions. The main curves correspond to the optimal field orientation directed along the principal symmetry axis of the ring (purple square in (d)), while the thin dashed curve shows the minimal-localization direction (blue circle in (d)). 
\textbf{(d)} Corresponding Lambert projection of $\bar{n}_1$ for the seven-spin network. 
In all calculations, $|\boldsymbol{B}_0| \approx 0.04$ T. The time-averaged populations in (b) and (d) were calculated over an evolution period of $0.5$ s.}
  \label{fig:spinsPolarizationDynFigure}
\end{figure}

We investigate the resulting polarization dynamics by direct
numerical integration of the von Neumann equation for the
five-spin and seven-spin clusters. For the five-spin tetrahedral network, Fig.~\ref{fig:spinsPolarizationDynFigure}(a) shows the temporal evolution of $n_j(t)$ when the magnetic field is aligned along the optimal orientation. Despite the initially unpolarized bath, polarization spreading
is strongly suppressed, and the time-averaged source population
remains close to $0.9$. Notably, this optimal direction no longer coincides with the $C_3$ symmetry axis identified for the single-excitation case (Fig.~\ref{fig:spinsExcitationDynFigure}(b)); the localization along this axis is markedly reduced. Instead, the global maximum shifts to a distinct direction lying within one of the mirror planes $\sigma_v$ of the residual point group, as shown by the purple square in Fig.~\ref{fig:spinsPolarizationDynFigure}(b). Remarkably, this maximal-localization direction is separated from the minimal-localization direction (dashed curve in Fig.~\ref{fig:spinsPolarizationDynFigure}(a), blue circle in Fig.~\ref{fig:spinsPolarizationDynFigure}(b)) by an angular distance of only $\sim 10^{\circ}$, which may be useful for magnetometric applications.

A qualitatively similar picture emerges for the seven-spin ``ring+tail'' network (Figs.~\ref{fig:spinsPolarizationDynFigure}(c,d)). The polarization initially placed on the tail spin (Spin~1) remains strongly localized, settling into a time-averaged plateau, while the direction of minimal localization leads to rapid polarization spreading across the ring. This confirms that the symmetry-protected bottleneck derived in Sec.~II.B extends robustly from the single-excitation limit to the many-body, initially maximally mixed bath regime, despite the exponentially larger phase space available to the polarization dynamics.

\subsection{Suppression of Spin Diffusion at a $^{12}$C-$^{13}$C Interface}

The compact-cluster results demonstrate strong field-dependent excitation and polarization dynamics. We now examine excitation and polarization dynamics at $^{12}$C-$^{13}$C interfaces coupled to extended spin environments. A central question is whether field-controlled suppression of excitation and polarization spreading also occurs in extended spin networks. In modern diamond quantum platforms engineered via CVD~\cite{Unden2018, vetter2026}, regions of distinct isotopic composition can be grown with atomic-layer precision. Such growth typically proceeds along the $[100]$ crystallographic axis, forming planar interfaces between spin-free $^{12}\text{C}$ domains and dense $^{13}\text{C}$ layers. At the atomic scale, such interfaces inevitably exhibit structural roughness, giving rise to protruding $^{13}\text{C}$ nuclear spins at the boundary.

\begin{figure*}
  \centering
  \includegraphics[width=1.0\textwidth]{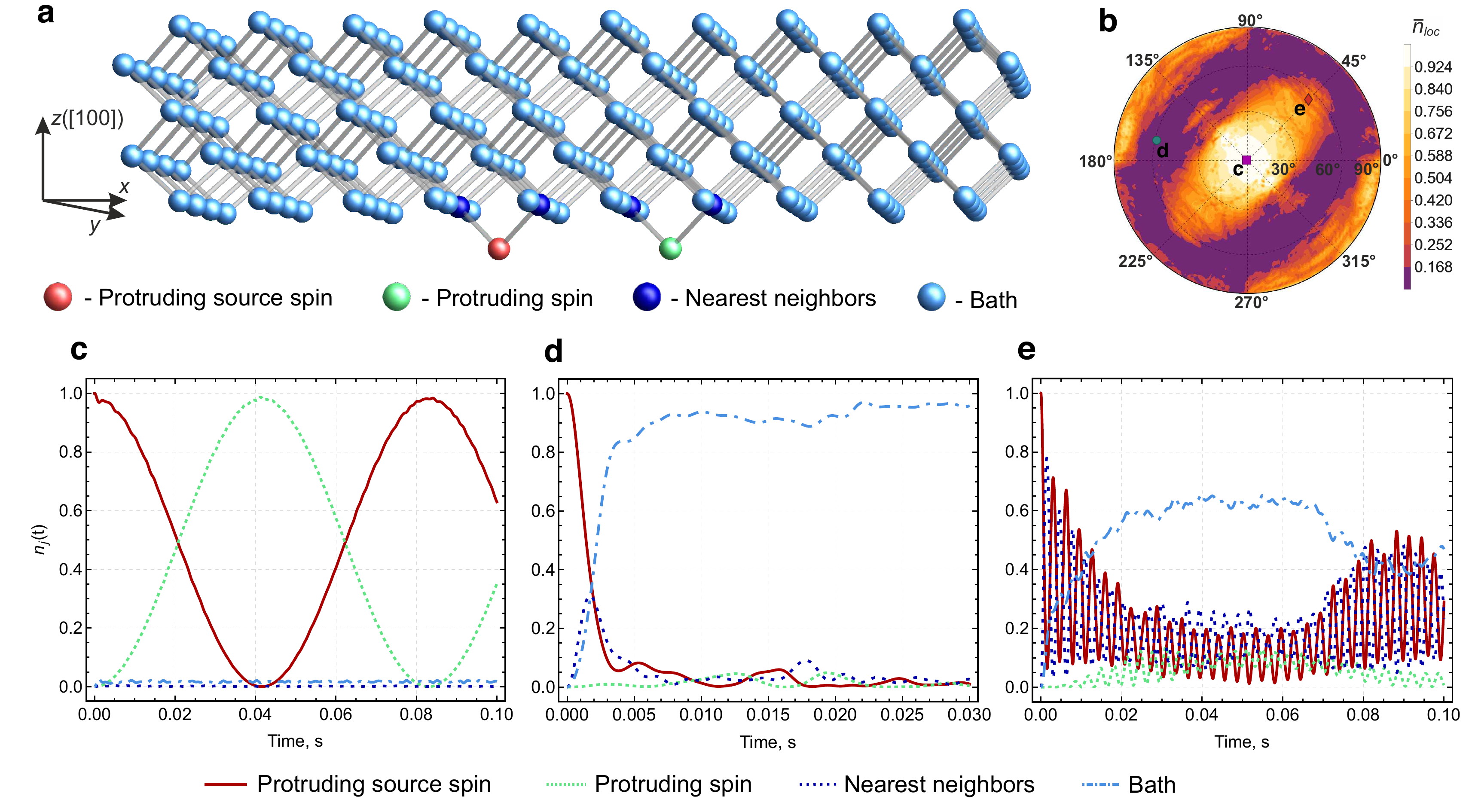}
  \caption{Tunable excitation localization and transport at a $^{12}$C-$^{13}$C interface. \textbf{(a)} Schematic of the 221-spin $^{13}$C network representing a truncated semi-infinite layer grown along the $[100]$ crystallographic direction. The interface contains two protruding spins (source spin and a second protruding spin), each surrounded by their nearest neighbors, with the remaining spins forming the bulk bath. The excitation is initially localized on the source spin. \textbf{(b)} Lambert azimuthal projection of the time-averaged population $\overline{n}_{\rm loc}$ retained within the interfacial cluster (the two protruding spins together with their nearest neighbors) as a function of the magnetic field orientation $(\theta_B, \phi_B)$. \textbf{(c)--(e)} Temporal evolution of the spin populations $n_j(t)$ for the three field orientations marked in (b): \textbf{(c)} $\mathbf{B} \parallel [100]$, \textbf{(d)} the minimal-localization direction, and \textbf{(e)} $\mathbf{B} \parallel [111]$. In all calculations, $|\mathbf{B}| \approx 0.04\,$T. The polar angle $\theta_B$ is measured from $z\parallel[100]$, and the azimuthal angle $\varphi_B$ from $x$ toward $y$. The time-averaged populations in (b) were calculated over an evolution period of 0.5 s.}
  \label{fig:LayerExcitationDynamics}
\end{figure*}

To investigate excitation transport at such a boundary, we model an extended cluster of 221 $^{13}\text{C}$ nuclear spins representing a truncated semi-infinite layer grown along the $[100]$ crystallographic direction (Fig.~\ref{fig:LayerExcitationDynamics}(a)). The interface contains two protruding $^{13}\text{C}$ spins separated along the boundary, while the remaining spins represent the bulk $^{13}\text{C}$ nuclear spin bath. Initially, a single excitation is localized on one of the protruding atoms (the source spin). 

A specific feature of the diamond lattice is important for interpreting the field dependence. Nearest-neighbor bonds are oriented along directions belonging to the $\langle111\rangle$ family. For $\boldsymbol{B}\parallel[100]$, all such bonds satisfy $\cos^2\theta_{\mathrm{nn}}=1/3$, so that both $J_{\mathrm{nn}}^{zz}$ and $J_{\mathrm{nn}}^\perp$ vanish in the secular model. Shortest-range interaction channels are therefore removed, while longer-range dipolar couplings remain.

Figure~\ref{fig:LayerExcitationDynamics}(b) shows the Lambert azimuthal projection of the time-averaged population retained within the interfacial subsystem, $\overline{n}_{\mathrm{loc}}$, comprising the two protruding spins and their respective nearest neighbors, as a function of the magnetic-field orientation $(\theta,\phi)$. The map reveals a broad region of enhanced localization around the $[100]$ growth axis ($\theta\approx0^\circ$).

The corresponding dynamics for three representative field orientations are shown in Figs.~\ref{fig:LayerExcitationDynamics}(c)-(e). For $\boldsymbol{B}\parallel[100]$ [Fig.~\ref{fig:LayerExcitationDynamics}(c)], where nearest-neighbor secular couplings vanish at the magic angle, the excitation undergoes slow, coherent exchange between the two protruding spins. Negligible population reaches their nearest neighbors or the bulk over the simulated interval, despite active dipolar couplings to the second coordination shell. For the minimum-localization direction [Fig.~\ref{fig:LayerExcitationDynamics}(d)], the excitation instead leaves the source within a few milliseconds and spreads into the bulk. For $\boldsymbol{B}\parallel[111]$ [Fig.~\ref{fig:LayerExcitationDynamics}(e)], a direction of particular experimental interest since it coincides with one of the possible NV-center axes, nearest-neighbor couplings remain nonzero, producing fast, multi-frequency coherent dynamics with substantial participation of the neighboring spins, while bulk leakage remains limited. As in the symmetric clusters considered in Sec. III.A, the angular distribution of regions of enhanced excitation retention in Fig. 3(b) appears to partially reflect the spatial symmetry of the underlying spin network. This suggests that local point-group symmetries of the dominant dipolar couplings may restrict excitation transfer even in the absence of global spatial symmetry. More generally, the observed suppression of excitation spreading may arise from the interplay of several mechanisms, including symmetry-induced restrictions and energy detunings associated with spatially inhomogeneous dipolar shifts. Identifying their relative contributions lies beyond the scope of the present study.

\begin{figure}
  \centering
  \includegraphics[width=0.45\textwidth]{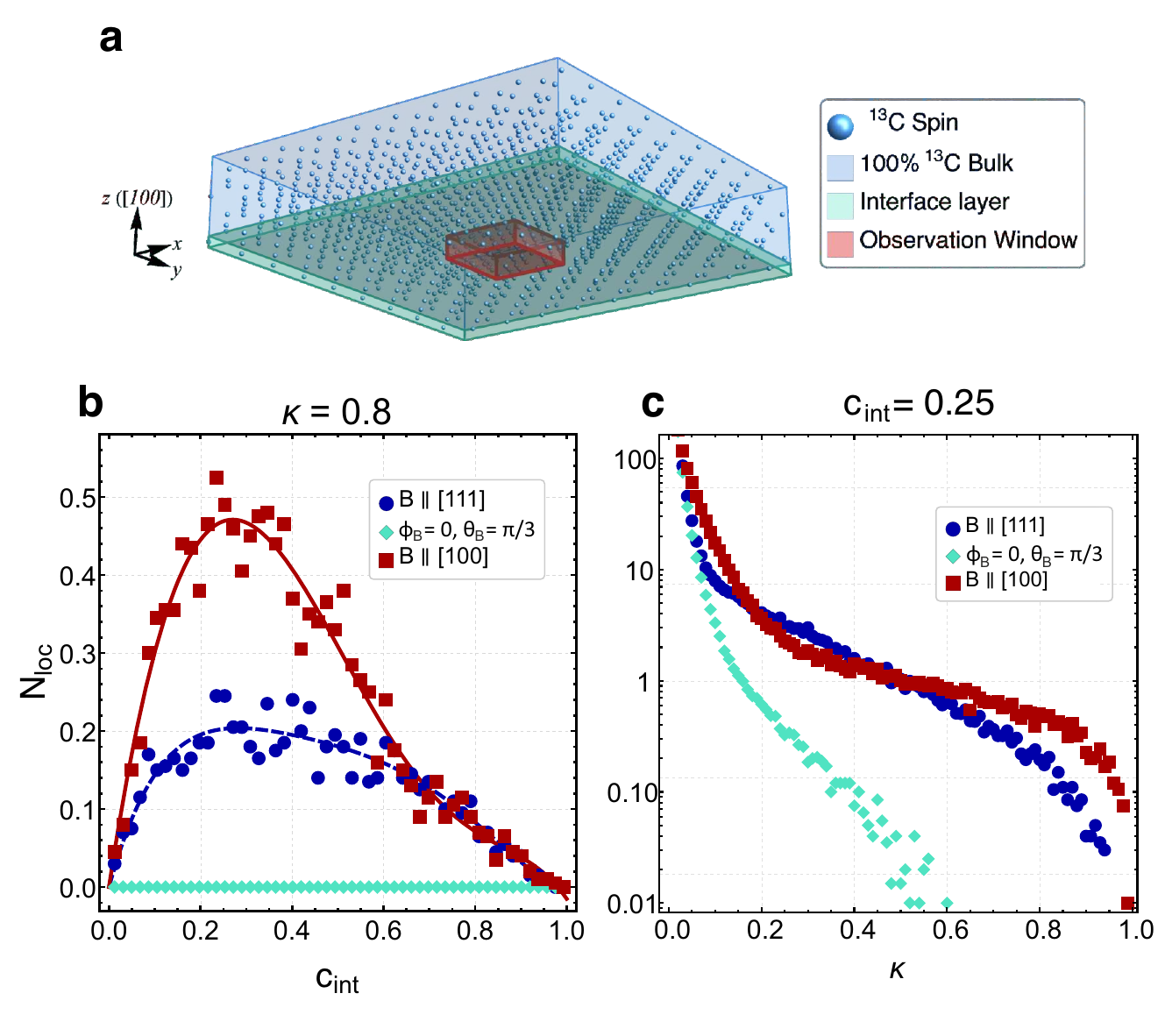}
  \caption{Localization of spin excitations at the $^{12}$C--$^{13}$C isotopic interface. 
  \textbf{(a)} Model network of $N=1296$ spins contained in a rectangular box of dimensions $25r_{\text{near}}\times25r_{\text{near}}\times5r_{\text{near}}$. A fully enriched $^{13}$C bulk (blue) is coupled to an interface layer (green) with $^{13}$C fraction $c_{\mathrm{int}}$. The red box marks the observation window, $5r_{\text{near}}\times5r_{\text{near}}$ wide and two atomic layers deep. A state is counted as localized if at least a fraction $\kappa$ of its probability density lies within this window. 
  \textbf{(b)} Ensemble-averaged number of localized states $N_{\mathrm{loc}}$ versus $c_{\mathrm{int}}$ at $\kappa=0.8$, averaged over $200$ random interface configurations for each $c_{\mathrm{int}}$. Lines guide the eye. 
  \textbf{(c)} $N_{\mathrm{loc}}$ versus $\kappa$ at $c_{\mathrm{int}}=0.25$ for the same field orientations; the vertical axis is logarithmic. For both panels, $|\boldsymbol{B}|\approx0.04$~T. Diamonds denote the field orientation $\theta_B=\pi/3$, $\phi_B=0$, measured relative to the $[100]$ axis.}
  \label{fig:InterfaceLocalization}
\end{figure}

The results above, obtained for a single representative pair of protruding spins, raise a natural question: is the observed field-controlled localization a generic property of atomically rough $^{12}$C-$^{13}$C interfaces, or an artifact of this particular configuration? To address this, we investigate a much larger spin network ($25 \times 25 \times 5$ nearest-neighbor distances $r_{\text{near}}$, $N=1296$ spins), restricted to the single-excitation subspace, modeling a realistic $[100]$-oriented heterostructure: a fully enriched ($100\%$) $^{13}$C bulk interfaced with pure $^{12}$C, separated by a single boundary layer of variable $^{13}$C fraction $c_{\text{int}}$. Rather than following the real-time dynamics, we characterize the spatial structure of the system's eigenstates directly, quantified by the number of eigenstates $N_{\text{loc}}$ localized within a fixed observation window at the center of the interface layer, spanning $5 \times 5$ nearest-neighbor distances and two atomic layers in depth [Fig.~\ref{fig:InterfaceLocalization}(a)]. An eigenstate is counted as localized if it concentrates at least a fraction $\kappa$ of its probability density within this window, and $N_{\text{loc}}$ reveals a pronounced, non-monotonic dependence on the interface $^{13}$C fraction $c_{\text{int}}$, vanishing at both $c_{\text{int}} = 0$ and $c_{\text{int}} = 1$ and reaching a maximum at intermediate isotopic fractions. 

To ensure robust statistical comparison across different isotopic fractions, the total number of spins within this local window was kept strictly constant for any fraction $c_{\text{int}}$. We achieved this by compensating the interface layer spin deficiencies with spins randomly sampled from the adjacent fully enriched bulk layer (the 3rd layer) for each generated spatial configuration.

Figure~\ref{fig:InterfaceLocalization}(b) shows $N_{\text{loc}}$ at $\kappa=80\%$ as a function of the interface fraction $c_{\text{int}}$ for $\mathbf{B}_0 \parallel [100]$, $\mathbf{B}_0 \parallel [111]$, and an arbitrary field orientation ($\theta_B=\pi/3$, $\phi_B=0$) that breaks the local point-group symmetries of the diamond lattice. While the two high-symmetry directions sustain a significant number of localized eigenstates across a wide range of $c_{\text{int}}$, the third orientation exhibits a drastic suppression of localized states, with $N_{\text{loc}}$ practically vanishing over most of the parameter space. This qualitative disparity persists over a broad range of localization thresholds $\kappa$, as illustrated in Fig.~\ref{fig:InterfaceLocalization}(c) for $c_{\text{int}}=0.25$. These findings demonstrate that structural interface roughness ($0 < c_{\text{int}} < 1$) and high-symmetry magnetic field alignment act in concert to inhibit excitation diffusion into the bulk $^{13}\text{C}$ layer. Furthermore, the strong sensitivity of $N_{\text{loc}}$ to the boundary composition suggests that measuring spin localization could serve as a sensitive diagnostic tool for probing the atomic-scale morphology of isotopic interfaces.

\begin{figure}
  \centering
  \includegraphics[width=0.5\textwidth]{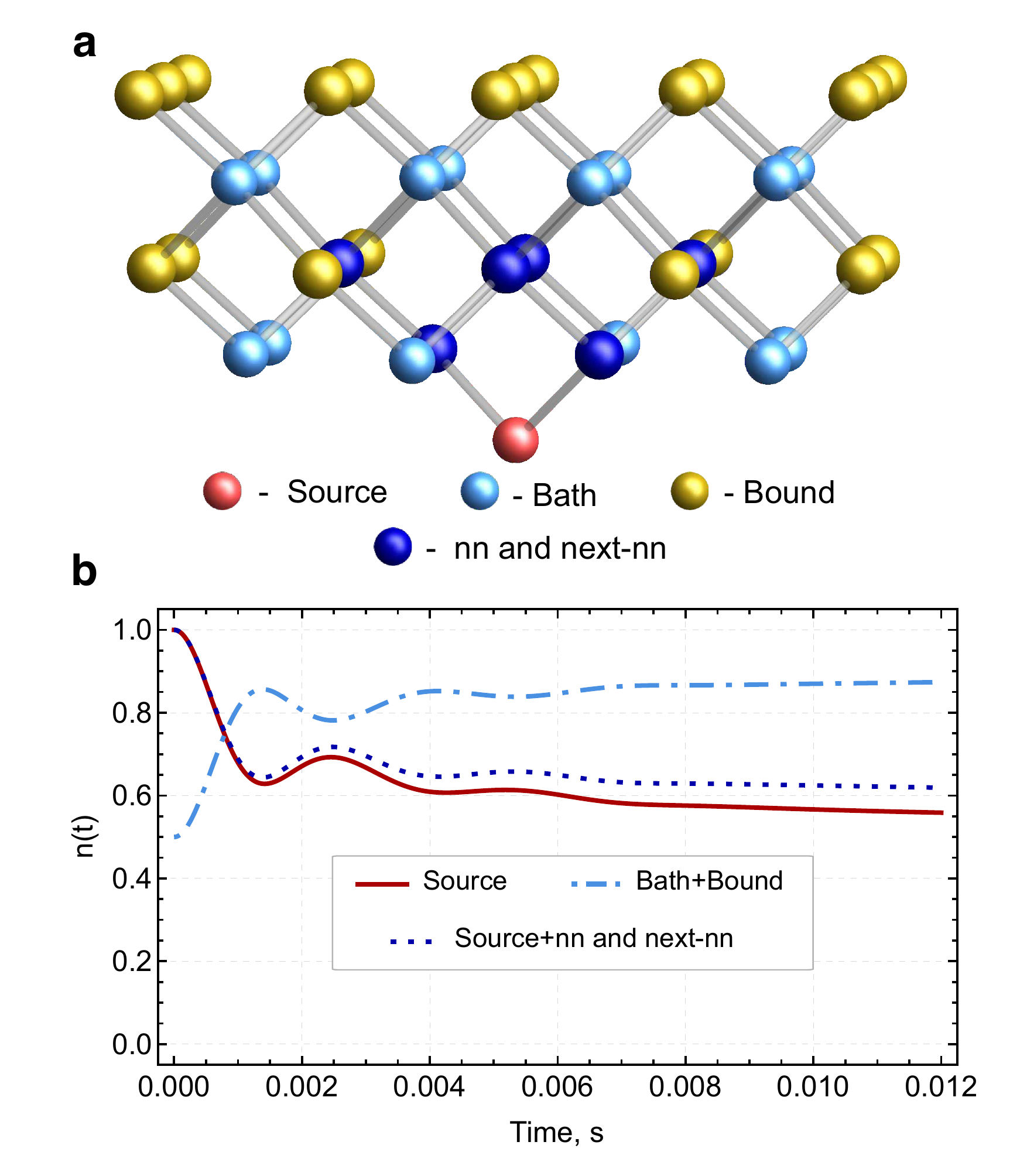}
  \caption{Localization of a polarization perturbation under many-body dynamics at an open $^{12}$C--$^{13}$C interface. 
\textbf{(a)} Schematic of the 42-spin network modeling an open isotopic boundary: a protruding source spin (red), its nearest neighbors and their respective nearest neighbors (green), the bulk bath (blue), and boundary dissipative spins (yellow) subject to Lindblad depolarizing channels.
\textbf{(b)} Temporal evolution of the shifted group polarization $n(t) = \frac{1}{2} - \sum_j \langle \hat{I}_j^z(t) \rangle$ evaluated for three spin groups: the source spin (red solid curve), the local cluster comprising the source together with its nearest and their nearest neighbors (green dotted curve), and the remaining spins of the network (blue dashed-dotted curve). Initially, the source spin is fully polarized ($n_1(0)=1$), while all other spins are completely unpolarized ($n_{j>1}(0)=0.5$). The external magnetic field is oriented along the $[111]$ crystallographic axis, aligned with one of the bonds connecting the source to its nearest neighbors ($|\mathbf{B}_0| \approx 0.04\,$T). }
  \label{fig:42spinsPolarizationTN}
\end{figure}

While the single-excitation analysis confirms that spatial roughness suppresses bulk diffusion, the many-body evolution of a local polarization perturbation in an initially unpolarized bath must also be considered. To verify whether the polarization remains localized under these conditions, we simulate the non-equilibrium spin dynamics in a 42-spin $^{13}\text{C}$ network conforming to the diamond lattice [Fig.~\ref{fig:42spinsPolarizationTN}(a)]. To prevent unphysical finite-size reflection artifacts and effectively model an open interface coupled to a semi-infinite $^{13}\text{C}$ bulk, local Lindbladian depolarizing channels are attached to the outermost boundary spins of the cluster (yellow spheres in Fig.~\ref{fig:42spinsPolarizationTN}(a)):
\begin{equation}
\mathcal{D}[\hat{\rho}] = \sum_{m \in \text{bound}} \gamma_{m} \left( \hat{I}_m^x \hat{\rho} \hat{I}_m^x + \hat{I}_m^y \hat{\rho} \hat{I}_m^y + \hat{I}_m^z \hat{\rho} \hat{I}_m^z - \frac{3}{4} \hat{\rho} \right),
\label{eq:depolarization}
\end{equation}
where $\gamma_{m} = 0.25 J_{m}$ denotes the boundary depolarization rate, where $J_m= \left( \sum_{j\in\mathcal M_m} |J^\perp_{mj}|^2 \right)^{1/2}$ and $\mathcal M_m$ contains the missing nearest neighbors of the boundary spin $m$ in the extended lattice. The time evolution of the density matrix under the combined secular dipolar Hamiltonian and boundary dissipators was obtained using the tree tensor network (TTN) approach within the time-dependent variational principle (TDVP) method (see Appendices~A--D), implemented in the QTensorNet toolkit \cite{QTensorNet2026}. The maximum bond dimension, i.e., the largest dimension of the auxiliary bonds, was set to $\chi_{\mathrm{max}}=400$, whereas the SVD truncation threshold was $\epsilon=10^{-9}$.

We consider an initial non-equilibrium state where the protruding source spin is fully polarized ($n_1(0)=1$, $\langle \hat{I}_1^z(0) \rangle = -1/2$), while the remaining spins of the network reside in the completely unpolarized state ($n_{j>1}(0)=0.5$, $\langle \hat{I}_{j>1}^z(0) \rangle = 0$). The external magnetic field is aligned along the $[111]$ crystallographic direction, matching the bond axis connecting the source spin to one of its nearest neighbors.

Figure~\ref{fig:42spinsPolarizationTN}(b) displays the real-time evolution of the shifted group polarization $n(t) = \frac{1}{2} - \sum_{j \in \mathcal{G}} \langle \hat{I}_j^z(t) \rangle$ evaluated for different spatial groups $\mathcal{G}$ of the network spins. Initially, the fully polarized source spin corresponds to $n_1(0)=1$, while each unpolarized bath spin has $n_{j>1}(0)=0.5$. Following initial coherent oscillations on a millisecond timescale, the source population drops to a local plateau ($n \approx 0.55$), while the population confined within the interfacial cluster, which comprises the source spin, its nearest neighbors, and their respective nearest neighbors, settles into a persistent, elevated plateau ($n \approx 0.62$). Despite continuous dipolar flip-flops and active boundary depolarization, the interfacial polarization shows little further leakage into the bulk over the simulated time interval. Within this 42-spin model, the result indicates that interface geometry and magnetic-field alignment can strongly suppress polarization spreading. Whether the effect persists for more realistic interface configurations requires further study. This suppression may contribute to the persistent residual nuclear magnetization observed in experiments on atomically thin $^{13}\text{C}$ layers in diamond (Fig.~3(a) in Ref.~\cite{vetter2026}).

\section{CONCLUSIONS}

In this work, we have demonstrated that the orientation of an external magnetic field provides control over excitation and polarization transport in $^{13}$C nuclear-spin networks in diamond. In symmetric clusters, group-theoretical selection rules identify inaccessible excitation-transfer sectors and constrain the accessible dynamical subspace. The occurrence of maximal excitation and polarization retention at symmetry-preserving field orientations supports a qualitative contribution of these restrictions to the observed localization. The degree of retention, however, also depends on the dipolar coupling strengths and the dynamics within the allowed subspace.

Extending our analysis to $^{12}$C-$^{13}$C interfaces, we found that atomic-scale boundary roughness and magnetic-field orientation jointly control nuclear spin transport. Interface roughness and field alignment along directions such as $[100]$ and $[111]$ support localized boundary states and strongly suppress excitation and polarization leakage into the bulk. The $[100]$ direction has the additional feature that all nearest-neighbor secular couplings vanish at the magic angle, which may further enhance the suppression of transport. However, substantial suppression also occurs for field directions where these couplings remain nonzero, such as $[111]$, so nearest-neighbor cancellation is not a necessary condition for the observed retention. Irrespective of the underlying microscopic mechanisms, our numerical modeling, combining single-excitation dynamics, spectral analysis of large networks, and open-system tree tensor network simulations, demonstrates that magnetic-field orientation provides an effective means of controlling excitation and polarization transport at isotopic interfaces.

These findings suggest a possible contribution to the persistent nuclear magnetization observed in recent experiments on atomically thin $^{13}$C layers. Furthermore, the demonstrated control over spin localization opens prospects for implementing long-lived quantum memories and characterizing the atomic-scale morphology of isotopic interfaces in diamond.

\begin{acknowledgments}
This work was carried out within the ``Spindyn'' project under the Belarus--JINR joint research coordination plan and was supported by the National Academy of Sciences of Belarus program ``Convergence'' (Task No. 3.1.02) and the Belarusian Republican Foundation for Fundamental Research (BRFFR, Grant No. F26RNF-169). 

The authors thank the HybriLIT group at JINR for computational resources and support for the large-scale tensor-network simulations performed on the HybriLIT heterogeneous computing platform (LIT, JINR).
\end{acknowledgments}

\appendix

\section{Tree tensor networks}

The state vector $\ket{\Psi}$ in the multi-site Hilbert space $\mathcal{H}$ is defined by
\begin{equation}
\ket{\Psi} = \sum_{s_1, \dots, s_N} \Psi_{s_1, \dots, s_N} \ket{s_1, \dots, s_N},
\label{Psidef}
\end{equation}
where $s_i = 1, \dots, d_i$ are the physical indices (with $d_i$ being the local dimension) for the $i$-th site ($i = 1, \dots, N$), $\ket{s_1, \dots, s_N} = \ket{s_1} \otimes \dots \otimes \ket{s_N}$ are the basis vectors in $\mathcal{H}$, $\ket{s_i}$ are the local basis states on site $i$, and $\Psi_{s_1, \dots, s_N}$ are complex amplitudes.

The amplitudes $\Psi_{s_1, \dots, s_N}$ are interpreted as a rank-$N$ tensor and can be decomposed into a tree tensor network (TTN) \cite{PhysRevB.65.155116, PhysRevB.88.035138, Barry_Friedman_1997, PhysRevB.90.125154, PhysRevA.81.062335, PhysRevB.82.205105, PhysRevB.80.235127, PhysRevA.74.022320}
\begin{equation}
\Psi_{s_1, \dots, s_N} = \sum_{Q_1, \dots, Q_N} T^{[1]}_{s_1, Q_1} \dots T^{[N]}_{s_N, Q_N}.
\label{Psidecomp}
\end{equation}
Here, each tensor $T^{[i]}_{s_i, Q_i}$ is associated with the $i$-th site and possesses a set of auxiliary indices $Q_i$ such that each auxiliary index is a part of exactly two tensors.

In general, not all tensors in a tree tensor network necessarily have physical indices, but this is not the case in the present study. 
Moreover, we consider that the connections between tensors via auxiliary indices form a graph which is free from loops. 

It is important to note that the decomposition of the amplitudes $\Psi_{s_1,\dots,s_N}$ into a tree tensor network is not unique and exhibits gauge invariance. 
Consider two tensors $T^{[i]}$ and $T^{[j]}$ that share a common auxiliary index $q_k$, and let $Q_i \setminus q_k$ denote all auxiliary indices of $T^{[i]}$ except $q_k$, and similarly $Q_j \setminus q_k$ for $T^{[j]}$. 
Obviously, the state vector remains unchanged under the transformation
\begin{align}
T^{[i]}_{s_i, Q_i} &\to \widetilde{T}^{[i]}_{s_i, Q_i} = \sum_{q'_k} T^{[i]}_{s_i, Q_i \setminus q'_k, q'_k} \, G_{q'_k, q_k}, 
\label{gauge1}\\
T^{[j]}_{s_j, Q_j} &\to \widetilde{T}^{[j]}_{s_j, Q_j} = \sum_{q''_k} T^{[j]}_{s_j, Q_j \setminus q''_k, q''_k} \, (G^{-1})_{q_k, q''_k}, 
\label{gauge2}
\end{align}
where $G$ is an arbitrary invertible matrix acting on the auxiliary space corresponding to index $q_k$. 
The transformations~(\ref{gauge1}) and~(\ref{gauge2}) preserve the state vector in the Hilbert space, i.e., they constitute gauge transformations.

The gauge freedom allows one to impose a convenient canonical form on a loop-free tree tensor network. 
In particular, a loop-free tree tensor network can be exactly orthogonalized around a certain center $r$. 
To carry out this orthogonalization, one first selects a node $r$ as the root and orients all edges of the tree towards this center. 
For every tensor $T^{[i]}$ that is not the center, let $q_{i \to r}$ denote the auxiliary index connecting $T^{[i]}$ to the neighboring tensor on the path towards $r$. 
The remaining auxiliary indices $Q_i \setminus q_{i \to r}$ together with the physical index $s_i$ are gathered into a composite index denoted by $(s_i, Q_i \setminus q_{i \to r})$. 
The tensor is then referred to as an isometry if it satisfies the unitarity condition
\begin{equation}
\sum_{(s_i,\, Q_i \setminus q_{i\to r})} \left( T^{[i]}_{(s_i, Q_i \setminus q_{i\to r}), q_{i\to r}} \right)^* \, T^{[i]}_{(s_i, Q_i \setminus q_{i\to r}), q'_{i\to r}} = \delta_{q_{i\to r},\, q'_{i\to r}}.
\label{isometry_condition}
\end{equation}

Condition~(\ref{isometry_condition}) ensures that the tensor acts as an isometry, mapping the physical and leaf-ward auxiliary indices to the single edge pointing toward the root.
Once this isometric form is imposed on every non-center tensor, the entire network is said to be orthogonalized around $r$. 
Such a configuration can be constructed by recursively traversing the tree graph from the leaves toward the root $r$ and imposing the gauge condition~(\ref{isometry_condition}) at each step (for instance, via QR decomposition).

\section{Time-dependent variational principle}

The time-dependent variational principle (TDVP) \cite{PhysRevB.94.165116, PhysRevLett.107.070601} provides a powerful framework for simulating the real-time evolution of quantum states represented as loop-free tree tensor networks.
The method solves the projected Schr\"odinger equation
\begin{equation}
\frac{d\ket{\Psi[T]}}{dt} = -\frac{i}{\hbar} \mathcal{P}_{T_{\ket{\Psi[T]}}} \hat{H} \ket{\Psi[T]},
\label{eq:tdvp_schrodinger}
\end{equation}
where $\hat{H}$ is the system Hamiltonian expressed in energy units, which can be represented as a tensor network with the same graph structure as the TTN state $\ket{\Psi[T]}$, and $\mathcal{P}_{T_{\ket{\Psi[T]}}}$ is the orthogonal projector onto the tangent space of the TTN manifold at the state $\ket{\Psi[T]}$.
TDVP projects the exact evolution onto this tangent space, yielding an optimal approximation of the true dynamics within the restricted variational class.

For an arbitrary loop-free TTN, this projector takes the form \cite{Bauernfeind2020}
\begin{widetext}
\begin{equation}
\mathcal{P}_{T_{\ket{\Psi[T]}}} = \sum_{i=1}^N \mathds{1}_{s_i} \otimes \sum_{Q_i} \ket{q_1^{[i]}, \dots, q_{r_i}^{[i]}} \bra{q_1^{[i]}, \dots, q_{r_i}^{[i]}}
- \sum_{\langle i,j\rangle_{q_k}} \sum_{q_k, q_k'} \ket{q_k'^{[j]}} \bra{q_k'^{[j]}} \otimes \ket{q_k^{[i]}} \bra{q_k^{[i]}},
\label{eq:tdvp_projector}
\end{equation}
\end{widetext}
where $\langle i,j\rangle_{q_k}$ denotes all nearest-neighbor pairs connected by link $q_k$, $\ket{q_1^{[i]}, \dots, q_{r_i}^{[i]}} = \ket{q_1^{[i]}} \otimes \dots \otimes \ket{q_{r_i}^{[i]}}$ are the basis vectors in the auxiliary space, and the states $\ket{q_k^{[i]}}$ are the orthonormal basis states of the TTN segment attached to site $i$ through link $q_k$ when the network is orthogonalized around $i$. The first sum corresponds to forward time evolution of the site tensors, while the second sum implements backward evolution of the bond tensors, a direct consequence of the gauge-fixing condition imposed on the tangent vectors.

The basis states $\ket{q_k^{[i]}}$ can be obtained as
\begin{equation}
\ket{q_k^{[i]}} = \sum_{s_{1} \dots s_{r} \in \mathcal{S}_{q_k}^i} \,
\Bigl( \prod_{\ell \in \mathcal{S}_{q_k}^i} T^{[\ell]}_{s_\ell, Q_\ell} \Bigr)_{q_k} \,
\ket{s_{1} \dots s_{r}}.
\label{eq:qk_state}
\end{equation}
Here, $\mathcal{S}_{q_k}^i$ is the segment of the tensor network, i.e., the subset of its physical and auxiliary indices that is obtained by cutting index $q_k$ and that does not contain site $i$.
These states satisfy the orthonormality condition $\langle q_k^{[i]} | q_k'^{\,[i]} \rangle = \delta_{q_k, q_k'}$.

To allow dynamical growth of the bond dimensions while maintaining variational optimality, the two-site TDVP (2TDVP) scheme extends the projection to pairs of neighboring tensors. Consider two adjacent sites $i$ and $j$ connected by link $q_k$. The effective two-site Hamiltonian is defined as \cite{Bauernfeind2020}
\begin{equation}
H^{\text{eff}}_{i,j} = \bra{s_i, s_j, Q_i \setminus q_k, Q_j \setminus q_k} \hat{H} \ket{s_i', s_j', Q'_i \setminus q'_k, Q'_j \setminus q'_k},
\label{eq:twosite_hamiltonian}
\end{equation}
with 
\begin{equation}
\ket{Q_i \setminus q_k} = \bigotimes_{q_m \in Q_i \setminus q_k} \ket{q_m^{[i]}},
\label{eq:Qiwoqk_state}
\end{equation}
where the basis states $\ket{q_m^{[i]}}$ are constructed from the orthogonalized TTN segments around the pair $(i,j)$.
With the effective two-site Hamiltonian defined, the 2TDVP algorithm advances the state of a TTN from time $t$ to $t + dt$ by sweeping from a chosen \emph{start node} to a designated \emph{end node}. 
Each local update step for a pair of neighboring sites $(i,j)$ proceeds as follows:
\begin{enumerate}
    \item Orthogonalize the TTN such that site $i$ is the orthogonality center.
    \item Contract the site tensors $T^{[i]}_{s_i, Q_i}$ and $T^{[j]}_{s_j, Q_j}$ along link $q_k$ to form a combined two-site tensor $T^{[i,j]}_{s_i, s_j, Q_i \setminus q_k, Q_j \setminus q_k}$.
    \item Compute the effective two-site Hamiltonian $H^{\text{eff}}_{i,j}$ according to Eq.~\eqref{eq:twosite_hamiltonian} and evolve the combined tensor forward in time by solving the following ordinary differential equation:
    \begin{equation}
        \frac{dT^{[i,j]}(t)}{dt} = -\frac{i}{\hbar} \, H^{\text{eff}}_{i,j} \, T^{[i,j]}(t).
        \label{eq:Tijdyn}
    \end{equation}
    \item Reshape the evolved tensor into a matrix with rows $(s_i, Q_i \setminus q_k)$ and columns $(s_j, Q_j \setminus q_k)$ and perform a singular value decomposition (SVD). Truncating the smallest singular values allows the bond dimension $\chi_{q_k}$ to adapt dynamically.
    \item The left unitary factor replaces the tensor at site $i$, while the product of the singular values and the right unitary factor becomes the new tensor at site $j$, shifting the orthogonality center to $j$.
     \item If site $j$ is not the chosen end node, perform a backward time evolution of the new site tensor $T^{[j]}_{s_j, Q_j}$ to compensate for the bond contribution in the tangent space projector. 
    The backward evolution is governed by the one-site effective Hamiltonian for site $j$:
    \begin{equation}
        H^{\text{eff}}_j = \bra{s_j, Q_j} \hat{H} \ket{s_j', Q'_j}.
        \label{eq:singlesite_hamiltonian}
    \end{equation}
    The site tensor is then evolved according to the differential equation
    \begin{equation}
        \frac{dT^{[j]}(t)}{dt} = +\frac{i}{\hbar} \, H^{\text{eff}}_j \, T^{[j]}(t),
        \label{eq:Tjdyn}
    \end{equation}
    with the positive sign indicating evolution backward in time. 
    This step completes the local update for the pair $(i,j)$.
\end{enumerate}
A full time step is completed by sweeping through the TTN from a chosen start node to the end node and, for a second-order integrator, back again, both with a time step of $dt/2$. This hybrid strategy optimally balances entanglement growth and computational cost.

\section{Liouville space representation of the Lindblad equation}

The TDVP approach can be naturally applied to simulate the density matrix dynamics governed by the Lindblad equation with Lindbladian operators $\hat{C}_{m}$ and decay rates $\gamma_m$, i.e.
\begin{widetext}
\begin{equation}
    \frac{d\rho(t)}{dt} = -\frac{i}{\hbar} \bigl[ \hat{H}(t), \rho(t) \bigr] + \sum_{m} \gamma_{m} \bigl(\hat{C}_{m} \rho(t) \hat{C}_{m}^{\dagger} - \frac{1}{2} \{\hat{C}_{m}^{\dagger} \hat{C}_{m}, \rho(t)\} \bigr),
    \label{eq:VonNeumann}
\end{equation}
\end{widetext}
by reformulating Eq.~\eqref{eq:VonNeumann} in the language of Liouville space. 
To achieve this, the density matrix $\hat{\rho}(t)$ must be vectorized into a vector $\ket{\rho(t)}$ in the extended Hilbert space $\mathcal{H} \otimes \mathcal{H}^*$, where the Lindblad equation takes the form of an ordinary differential equation for the state vector, also called the unraveled master equation (UME) \cite{PhysRevResearch.4.023216}:
\begin{equation}
    \frac{d\ket{\rho(t)}}{dt} = \mathcal{L}(t) \ket{\rho(t)}.
    \label{eq:VecVonNeumann}
\end{equation}
Here, the Liouvillian superoperator $\mathcal{L}(t)$ acts linearly on the vectorized density matrix and is given by 
\begin{widetext}
\begin{equation}
    \mathcal{L}(t) = -\frac{i}{\hbar} \Bigl( \hat{I}_N \otimes \hat{H}(t) - \hat{H}^T(t) \otimes \hat{I}_N \Bigr) + \sum_m \gamma_m \bigl( \hat{C}_{m}^{*} \otimes \hat{C}_{m} - \frac{1}{2} \Bigl( \hat{I}_N \otimes (\hat{C}_{m}^{\dagger} \hat{C}_{m}) + (\hat{C}_{m}^{T} \hat{C}_{m}^{*}) \otimes \hat{I}_N \bigr) \bigr),
    \label{eq:Liouvillian}
\end{equation}
\end{widetext}
where $\hat{I}_N$ denotes the identity operator acting in the original $N$-particle Hilbert space $\mathcal{H}$.

\section{Summation and tensor product of tensor networks}

To solve the Schr\"odinger or the Lindblad equation using the tensor network approach, the system Hamiltonian $\hat{H}$ or the Liouvillian superoperator $\mathcal{L}$ can be represented as a tensor network. This inherently requires the ability to perform basic operations such as the summation and tensor product of two tensor networks.
To simplify the definition of these operations, we consider the case where the two tensor networks share an identical graph structure.

Within the second quantization formalism, the Hamiltonian is typically expressed as a sum of sequentially acting single-particle operators, taking the form $\hat{H} = \sum_i \omega_i \hat{a}_i + \sum_{i,j} j_{i,j} \hat{b}_i \hat{c}_j + \dots$. The construction of a single term from this sum as a tensor network is a trivial task: it requires the sequential contraction the local single-particle operators with corresponding tensors of a tensor network encoding the identity operator in the $N$-particle Hilbert space. 
Consequently, the construction of the full $\hat{H}$ or $\mathcal{L}$ operator reduces to summing or taking the tensor product of these single terms.

\subsection{Summation}

Consider the summation of two tensor networks, which yields a new tensor network with tensors $T^{(\text{sum})[i]}$. To perform the summation, the auxiliary links are concatenated. Let $Q_i = \{q_1, \dots, q_{r_i}\}$ and $Q'_i = \{q'_1, \dots, q'_{r_i}\}$ denote the sets of auxiliary indices for the $i$-th site of the first and second networks, respectively. The new tensor $T^{(\text{sum})[i]}_{s_i, Q''_i}$ possesses auxiliary indices $Q''_i = \{q''_1, \dots, q''_{r_i}\}$, where the dimension of each new index $q''_k$ is the sum of the dimensions of $q_k$ and $q'_k$. The components of the new tensor are constructed to be block-diagonal with respect to the auxiliary spaces:
\begin{widetext}
\begin{equation}
T^{(\text{sum})[i]}_{s_i, Q''_i} = 
\begin{cases} 
T^{(1)[i]}_{s_i, Q_i} & \text{where each } q_k = q''_k \text{ if } q''_k \le \dim(q_k) \text{ for all } k \in \{1, \dots, r_i\}, \\
T^{(2)[i]}_{s_i, Q'_i} & \text{where each } q'_k = q''_k - \dim(q_k) \text{ if } q''_k > \dim(q_k) \text{ for all } k \in \{1, \dots, r_i\}, \\
0 & \text{otherwise}.
\end{cases}
\label{eq:TN_addition}
\end{equation}
\end{widetext}
The exact summation of tensor networks leads to an unlimited growth of the auxiliary index dimensions. Thus, SVD must be applied to each auxiliary index $q_k$ to discard small singular values and control the bond dimension $\chi_{q_k}$.

\subsection{Tensor product}

The tensor product of two tensor networks is constructed by taking the local tensor product of the corresponding site tensors. 
The tensors of the resulting network can be found as
\begin{equation}
T^{(\text{prod})[i]}_{s_i, s'_i, Q''_i} = T^{(1)[i]}_{s_i, Q_i} \otimes T^{(2)[i]}_{s'_i, Q'_i},
\label{eq:TN_multiplication}
\end{equation}
where $Q''_i = Q_i \cup Q'_i$ represents the composite set of auxiliary indices. 
This local sequential tensor multiplication increases the number auxiliary indices, generating duplicate links on a tensor network graph. 
To eliminate these extra links, one must subsequently contract neighboring tensors of the new tensor network along the composite links and apply SVD, discarding small singular values.

\nocite{*}

\bibliography{bib_arXiv}

\end{document}